\documentclass[aps,prl,reprint,letterpaper,superscriptaddress,amsmath,amssymb,longbibliography,floatfix]{revtex4-2}
\usepackage{graphicx}
\usepackage{bm}
\usepackage[hidelinks]{hyperref}

\makeatletter
\g@addto@macro\@affil@present@script{%
  \ifnum\@tempcnta=1\relax
    \textsuperscript{,\,\ensuremath{\ast}}%
  \fi
}
\makeatother
\begin{document}
\renewcommand{\thetable}{\arabic{table}}
\title{Reinforcement learning of circling-and-wandering under information-scarce conditions}

\author{Mina Mahboubi}
\thanks{These authors contributed equally to this work.}
\affiliation{Department of Biology, Temple University, Philadelphia, Pennsylvania, USA}

\author{Meisam Zaferani}
\email{mzaferani@princeton.edu}
\affiliation{Omenn-Darling Bioengineering Institute, Department of Mechanical and Aerospace Engineering,
and Department of Molecular Biology, Princeton University, Princeton, New Jersey 08544, USA}

\begin{abstract}
Living microswimmers exhibit diverse modes of motility, with intermittent stochastic switching between them. Both the switching strategy itself and its fine-tuning have been shown to improve the ability of these swimmers to search effectively for targets. Recently, circling-and-wandering (C\&W) motility has been observed in chemically stimulated mammalian sperm, which stochastically switch between swimming in circles and wandering (persistent random walks). Modeling sperm as active chiral Brownian agents capable of reversing their chirality, we use reinforcement learning to investigate how the availability of spatial information in a chemical landscape and the modulation of the swimmer's rotational speed govern the emergence of C\&W. In an information-rich chemical landscape, the agent learns to wander toward the target and start circling upon reaching the target's vicinity. Remarkably, in the zone-based chemical landscape, where the agent receives coarse spatial information, intermittent C\&W emerges as a learned search strategy without the switching dynamics being prescribed in the model. We show that the emergence of this behavior depends on the angular speed of the swimmer, suggesting an important role for chemical stimulation in promoting C\&W. These findings suggest a functional role for C\&W in mammalian sperm chemotaxis when chemical information is partially observable.
\end{abstract}

\maketitle

Biological microswimmers navigate complex fluidic environments to search for targets and/or perform certain functions. This navigation requires fine-tuning their swimming behavior by controlling key characteristics of their motility, including when and how they reorient. In canonical bacterial run-and-tumble chemotaxis, for instance, \textit{Escherichia coli} alternates straight runs with reorienting tumbles~\cite{BergBrown1972,Kurzthaler2024}, transiently suppressing tumbles when chemoattractant concentration rises along its path~\cite{Segall1986,Nakamura2021}. The resulting net drift is bounded by the rate at which the cell acquires sensory information~\cite{Mattingly2021}.

In some examples, chemotactic behavior emerges even without clear directional cues, and the statistical features of the timing of switches between phases of motion strongly influence search efficiency. For instance, it is known that a finite persistence length during search could potentially minimize the mean first-passage times in confinement~\cite{Tejedor2012,Rupprecht2016}. Additionally, intermittently alternating local exploration with rapid relocation shortens search times~\cite{Benichou2005,Benichou2006,Benichou2011}, and L\'evy walks can increase encounter rates with sparse targets, depending on spatial dimension and target distribution~\cite{Viswanathan1999,Raposo2003,Lomholt2008,Tejedor2012,Levernier2020}.

It is also known that stochastic switching between motility states in microswimmers, determined by the local concentration of chemoattractants, leads to two-state chemokinesis, which effectively localizes the search near targets without the swimmers measuring gradients directly~\cite{Kromer2020}.

\begin{figure}[!b]
\centering
\includegraphics[width=\linewidth]{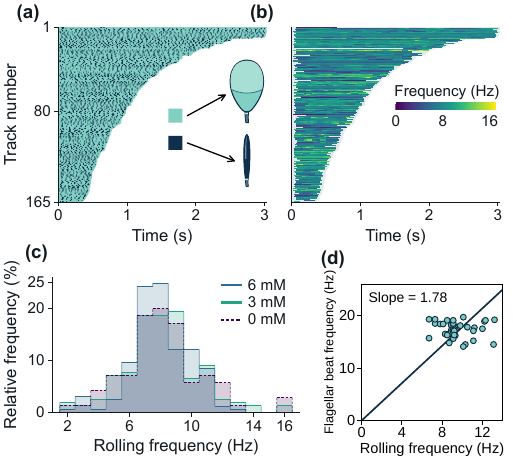}
\caption{Rolling dynamics of bovine sperm. (a) Head rolls (black) in 165 tracks recorded at 100 frames per second with $6\,\mathrm{mM}$ caffeine. (b) Inferred rolling frequencies for the same tracks. (c) Frequency distributions at three caffeine concentrations. (d) Flagellar beat frequency versus rolling frequency. A linear fit through the origin gives a slope of 1.78 beats per full rotation.}
\label{fig:1}
\end{figure}

Among all biological microswimmers, sperm cells provide a unique model system for studying how sensory and motility constraints shape the navigation of microswimmers. Sperm chemotaxis in marine invertebrates is well studied. Cells swim along circular or helical paths and adjust their flagellar curvature in response to the concentration changes that they sample along their paths, a strategy known as klinotaxis~\cite{Kaupp2008,Friedrich2007,Alvarez2014}. Recently, the coupling between stimulus and path (flagellar) curvature has been directly measured using optochemical control~\cite{Hamzeh2026}. Theoretical studies also show that chiral steering in sperm works reliably in the presence of noise~\cite{Friedrich2008,Friedrich2009} as well as fluid flows in the ocean~\cite{Lange2021}. Interestingly, this reliability comes from switching between discrete steering modes, which improves navigation, specifically when the noise is strong~\cite{Kromer2018}. In mammalian sperm, by contrast, chemotaxis remains an open and much-debated question~\cite{Eisenbach2006,PerezCerezales2015}. Inside the female reproductive tract, fluid flows, temperature, the rheology of the mucus, and the spatiotemporal profile of chemical cues are challenging to measure and replicate in a lab environment~\cite{PerezCerezales2015,Zaferani2026}.

\begin{figure}[!b]
\centering
\includegraphics[width=\linewidth]{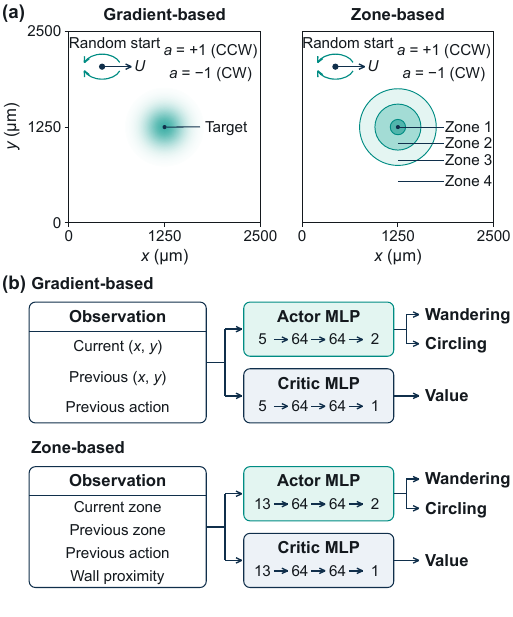}
\caption{Spatial cues and policy architecture. (a) Continuous (left) and zonal (right) landscapes. The sign $a$ sets the sense of rotation. (b) Observations supplied to the actor and critic for the two landscapes. The actor selects a motility state, and the critic estimates the expected discounted return given the observation.}
\label{fig:2}
\end{figure}

We recently observed a form of intermittent motility in chemically stimulated, hyperactivated bovine sperm swimming in shear-thinning viscoelastic fluids. These cells displayed a highly asymmetric flagellar beating pattern and switched stochastically between circular trajectories and persistent random walks~\cite{Zaferani2026}, with a mean residence time in each phase of approximately $10^3$ flagellar beat cycles. In simulations based on these experiments, this circling-and-wandering (C\&W) behavior improved dispersion through dense porous media~\cite{Zaferani2026}.

Whether the same stochastic switching can act as a chemotactic search strategy, helping a sperm cell find and remain near a chemical source when directional cues are fully or partially available, is still unclear. Addressing this question can provide new insights into the functional importance of this swimming behavior, particularly in the context of fertilization, and more broadly into how agents use stochastic search to find targets.

Reinforcement learning (RL) and information-theoretic methods offer a direct way to test which switching rules work best under specified environmental constraints~\cite{Littman2015,Colabrese2017,Singh2023}. Recent Bayesian, machine-learning, and RL studies have shown how chemotactic strategies, from temporal filtering to mode switching, depend on cell size, chemotactic noise, and whether local cues resolve the gradient direction~\cite{Auconi2022,LoisyEloy2022,Ramakrishnan2023,Caraglio2024,MunozGil2024,Rode2024,Alonso2024,Tovazzi2025}.

Here, we use high-speed measurements of the motility of bovine sperm treated with chemotactic agonists. Based on these measurements, we model a sperm cell as an active chiral Brownian swimmer that can reverse its direction of rotation. We then use actor-critic RL models to investigate whether C\&W emerges as a learned search strategy and, if so, under what environmental conditions. We discuss how spatial chemotactic information and modulation of angular speed shape swimming behavior. Finally, we discuss the significance of our results for fertilization and, more broadly, the use of RL to understand sperm transport in the female reproductive tract.

\textbf{Experimental characterization of rolling dynamics.}
The defining features of C\&W are a highly asymmetric flagellar beating pattern and intermittent rolling about the longitudinal axis of the cell~\cite{Zaferani2026}. During circling, rolling is suppressed, and the asymmetry of the flagellar beat leads to circular motion in one direction. When the cell switches to wandering, repeated rolling reverses the direction of rotation induced by the asymmetric beat. These reversals cancel the net turning tendency, leading to a persistent random walk with no net chirality.

To make this argument more quantitative and establish the characteristic timescale of rolling relative to the flagellar beat cycle, we first quantified the rolling dynamics of individual bovine sperm at different caffeine concentrations. See the Supplemental Material for details of the experimental procedures.

We tracked 165 sperm chemically stimulated with $6\,\mathrm{mM}$ caffeine using videomicroscopy at 100 frames per second. The paddle shape of the sperm head allowed us to identify individual rolling events from changes in the intensity of light transmitted through the head [black points in Fig.~\ref{fig:1}(a), Movie~S1]. From these measurements, we inferred the instantaneous rolling frequency along each trajectory, expressed as the number of full ($360^\circ$) rotations per second [Fig.~\ref{fig:1}(b)].

\begin{figure}[!t]
\centering
\includegraphics[width=\linewidth]{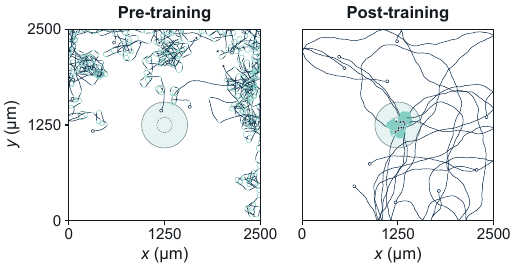}
\caption{Search with spatial coordinates before (left) and
after (right) training. Navy and turquoise indicate wandering
and circling, respectively, here and in Figs.~\ref{fig:4}
and~\ref{fig:5}. Shading marks the target region.}
\label{fig:3}
\end{figure}

\begin{figure*}[!t]
\centering
\includegraphics[width=0.8\textwidth]{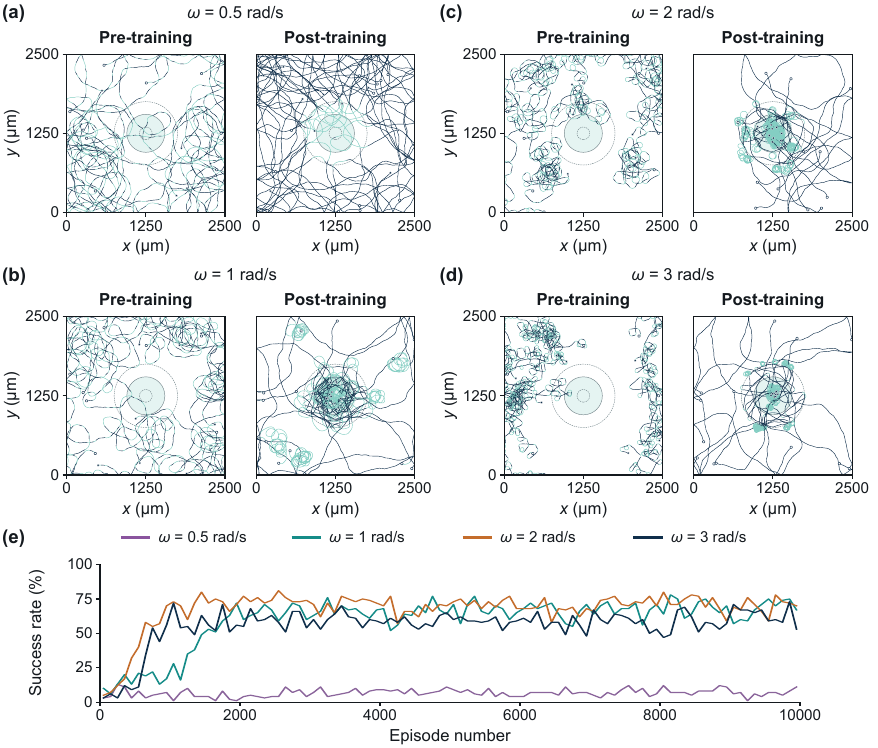}
\caption{Search with coarse spatial cues at fixed angular speed. (a) to (d) Trajectories before and after training at $\omega=0.5$, $1$, $2$, and $3\,\mathrm{rad/s}$, respectively. (e) Fraction of episodes ending in Zones~1 or~2, evaluated in consecutive blocks of 100 episodes. The shaded disks in the trajectory panels mark the target region.}
\label{fig:4}
\end{figure*}

The shape of the rolling frequency distribution is qualitatively preserved across caffeine treatments [Fig.~\ref{fig:1}(c), Movie~S2]. The estimated means and standard deviations from the binned data are $8.0\pm1.9$, $8.1\pm2.5$, and $8.2\pm2.6\,\mathrm{Hz}$ at 6, 3, and $0\,\mathrm{mM}$, respectively. Thus, the characteristic rolling frequency varies little across the concentrations tested.

We then measured the frequency of the asymmetric flagellar beat (Fig.~S1, Movie~S3). Figure~\ref{fig:1}(d) shows the flagellar beat frequency plotted against the rolling frequency. The fitted slope of 1.78 corresponds to approximately two beats per full rotation. Since each full rotation consists of two $180^\circ$ half-turns, we approximate continuous rolling as one half-turn per beat. We therefore use the beat period as the time step in our simulations and model the cell as a chiral active swimmer that can reverse its direction of rotation after each beat by rolling through $180^\circ$.

\textbf{A minimal model.}
We modeled the cell as a planar chiral swimmer with mean translational speed $U=100\,\mu\mathrm{m/s}$ and angular speed $\omega$ set by the flagellar beat~\cite{Zaferani2023}. Its position $\mathbf r=(x,y)$ and orientation $\theta$ evolve according to
\begin{align}
\dot{\mathbf r} &= U(\cos\theta,\sin\theta)
 +\sqrt{2D_t}\,\boldsymbol{\xi}_t(t),\label{eq:translation}\\
\dot\theta &= a\omega+\sqrt{2D_r}\,\xi_r(t).\label{eq:rotation}
\end{align}
Here, $D_t$ and $D_r$ are the translational and rotational diffusion coefficients, and the components of $\boldsymbol{\xi}_t$ and $\xi_r$ are independent Gaussian white noises with zero mean and unit intensity. Over one integration step $\Delta t$, the angular noise increment is Gaussian with zero mean and variance $2D_r\Delta t$. The rotational diffusivities for wandering, chiral, and C\&W motion ($D_r=0.05$, $0.14$, and $0.19\,\mathrm{s}^{-1}$, respectively) were taken from the experimental measurements reported in Table~1 of Ref.~\cite{Zaferani2026}.

The sign $a=\pm1$ specifies the direction of rotation in the swimming plane [Fig.~\ref{fig:2}(a)]. Each half-roll reverses $a$ from $+1$ to $-1$ or from $-1$ to $+1$. Over a full $360^\circ$ roll, $a$ changes sign twice and returns to its initial value (e.g., $+1\to-1\to+1$).

Without rolling, the swimmer traces a noisy circle of characteristic radius $U/\omega$. The normalized autocorrelation of its swimming velocity is $C_{vv}(t)=\cos(\omega t)\exp(-t/\tau)$, where $\tau=1/D_r$. Rolling at every beat reverses $a$ on successive steps. At fixed $\omega$, the deterministic angular displacements then cancel over each pair of beats, while rotational diffusion randomly reorients the swimmer. We refer to these two limits as the circling and wandering periods, respectively.

In our experiments with $6\,\mathrm{mM}$ caffeine in $1\%$ polyacrylamide, mean bout durations were $67\,\mathrm{s}$ for circling and $35\,\mathrm{s}$ for wandering~\cite{Zaferani2026}. These long bouts, each lasting on the order of $10^3$ flagellar beat cycles, are a key feature of C\&W behavior. We do not prescribe these durations in the model.

Using this minimal model of the cell, we simulated its chemotactic motion in two chemical landscapes [Fig.~\ref{fig:2}(a)]. In the gradient-based model, concentration varies continuously with distance from the target. In the zone-based model, four concentric regions encode discrete concentration levels. In both models, the target is at the center of a square of side $2500\,\mu\mathrm{m}$. We used rejection sampling to draw initial positions uniformly within Zone~4 and sampled the initial swimming orientation uniformly on $[0,2\pi)$. Upon collision with a confining wall, the agent is
scattered at an angle drawn at random from an
experimentally measured distribution. Since our
experiments revealed no correlation between the
angles of incidence and scattering, the scattering
angle is sampled independently of the incoming
swimming direction (Fig.~S2).

\textbf{Learning when to switch.}
To simulate chemotactic behavior, we used proximal policy optimization (PPO) within an actor-critic framework~\cite{Masoudi2025,Liu2025}. The actor assigns probabilities $p_0$ and $p_1$ to wandering and circling, respectively. Given the observation $o_t$ at decision $t$, the actor selects the motility mode $A_t$ according to
\begin{equation}
  \pi_\psi(i\mid o_t)=\Pr(A_t=i\mid o_t)=p_i(o_t),
  \qquad i\in\{0,1\},
\end{equation}
where $\psi$ denotes the actor's trainable parameters and $p_0+p_1=1$. Starting from $a=+1$, the signs on two successive beats are $(+1,-1)$ during wandering and $(+1,+1)$ during circling. The critic estimates the expected discounted return given the observation $o_t$,
\begin{equation}
  V_\phi(o_t)\approx
  \mathbb{E}_{\pi_\psi}\!\left[
    \left.\sum_{j=t}^{T}\gamma^{j-t}R_j\,\right|\,o_t
  \right],
\end{equation}
where $\phi$ denotes the critic's trainable parameters, $R_j$ is the reward accumulated over the two beats of decision $j$, $T$ is the number of decisions per episode, and $\gamma$ is the discount factor. We use the critic's value estimates to compute the advantages that guide policy updates [Fig.~\ref{fig:2}(b)]. Each network is a multilayer perceptron (MLP) with two hidden layers of 64 neurons each. The two swimming modes are predefined. The policy learns when and where to switch between them, determining their bout durations.

The gradient-based model is information-rich. That is, the agent observes its current and previous coordinates $(x,y)$ and its previous action (five inputs). The zone-based search is a partially observable RL problem. At decision $t$, the observation $o_t=(z_t,z_{t-1},A_{t-1},W_t)$ comprises four categorical variables encoded as 13 one-hot input features. Here, $z_t$ and $z_{t-1}$ are the current and previous zones, $A_{t-1}$ is the previous action, and $W_t$ indicates wall proximity. The zone label gives a range of radial distances from the target without specifying the exact position, distance, or direction to the target.

\textbf{Rewards.}
Both models reward the swimmer for approaching the target and remaining near it, and penalize wall encounters. At physical integration step $n$, the reward for the gradient-based model is
\begin{equation}
 r_n=R_{\rm prog}(d_{n-1}-d_n)+R_{\rm prox}(d_n)-P_{\rm wall,n},
 \label{eq:gradient_reward}
\end{equation}
where $d_n$ is the distance to the target center. For the zone-based model,
\begin{align}
 r_n={}&R_{\rm trans}(z_{n-1},z_n)+R_{\rm occ}(z_n)\nonumber\\
 &+\delta_{n,N}R_{\rm end}(z_n)-P_{\rm wall,n},
 \label{eq:zone_reward}
\end{align}
where $z_n$ is the zone at physical step $n$. The transition term rewards inward crossings and penalizes outward crossings. The occupancy term rewards time spent in the inner zones, and the Kronecker delta $\delta_{n,N}$ applies the terminal reward only at the final step $N=2000$. Table~\ref{tab:rewards} gives the zone-based reward parameters. The wall penalty in this model is
\begin{equation}
 P_{\rm wall,n}=0.003\,\mathbf{1}_{d_{\rm wall,n}<75\,\mu\mathrm{m}}
 +0.05\,\mathbf{1}_{\rm collision,n},
\end{equation}
where $d_{\rm wall,n}$ is the distance to the nearest wall and each indicator equals one when its condition holds at step $n$. See the Supplemental Material for details of the gradient-based reward.

\begin{table}[tb]
\caption{Zone-based reward parameters. Each row gives the transition rewards for leaving zone $i$, the occupancy reward per physical step in that zone, and the terminal reward for finishing there. All other transitions have zero reward. Wall penalties are additive.}
\label{tab:rewards}
\centering
\begin{tabular}{lrrrr}
\hline\hline
Zone $i$ & To $i-1$ & To $i+1$ & Occupancy & Terminal \\
\hline
1 & $\cdots$ & $-0.10$ & $+0.01$ & $+1.0$ \\
2 & $+0.10$ & $-0.05$ & $+0.002$ & $-0.5$ \\
3 & $+0.05$ & $-0.02$ & $0$ & $-1.0$ \\
4 & $+0.02$ & $\cdots$ & $0$ & $-2.0$ \\
\hline
\multicolumn{4}{l}{Wall proximity ($d_{\rm wall,n}<75\,\mu\mathrm{m}$)} & $-0.003$ \\
\multicolumn{4}{l}{Wall collision} & $-0.05$ \\
\hline\hline
\end{tabular}
\end{table}

The equations of motion were integrated with a time step $\Delta t=0.05\,\mathrm{s}$, representing one flagellar beat cycle. The agent selects an action every two beats ($0.1\,\mathrm{s}$), so the reward at decision $t$ is $R_t=r_{2t-1}+r_{2t}$. Each episode consists of $T=1000$ decisions, corresponding to 2000 beats and $100\,\mathrm{s}$ of simulated swimming. PPO maximizes the expected discounted return,
\begin{equation}
 J(\psi)=\mathbb{E}_{\pi_\psi}\!\left[\sum_{t=1}^{T}\gamma^{t-1}R_t\right],
\end{equation}
with discount factor $\gamma=0.99$ per decision. The total episode reward is the undiscounted sum $\sum_{t=1}^{T}R_t$.

\textbf{Search with spatial coordinates.}
We trained agents at $\omega=0.5$, $1$, $2$, and $3\,\mathrm{rad/s}$. These values span the experimental range measured for cells at different levels of stimulation, from unstimulated sperm ($0.5\,\mathrm{rad/s}$) to the upper end of the stimulated population ($3\,\mathrm{rad/s}$), with $1$ and $2\,\mathrm{rad/s}$ typical of stimulated cells~\cite{Zaferani2026}.

In the gradient-based model, untrained swimmers showed no apparent bias toward the target and, as expected, displayed only short bouts of circling and wandering (Fig.~\ref{fig:3}, Movie~S4). After $10^4$ episodes, the success rate exceeded $95\%$ at all four angular speeds. The learned policy separated the two modes in space. The swimmer wandered almost exclusively outside the target region of radius $300\,\mu\mathrm{m}$ and circled upon entering it. Wandering thus enabled long-range transport until the swimmer reached the target region, while circling kept it near the target after entry.

\textbf{Search with coarse spatial cues.}
We next asked whether the agent could locate the target in the zone-based landscape. We called an episode successful if the agent finished in the target region (Zone~1 or Zone~2). This criterion measures localization at the end of a trial, so a swimmer that visits the target can still finish outside it. Both zones count as successful final locations, although the terminal reward favors Zone~1 (Table~\ref{tab:rewards}).

Remarkably, at $\omega=1$, $2$, and $3\,\mathrm{rad/s}$, the agent learned to alternate extended bouts of wandering with extended bouts of circling [Fig.~\ref{fig:4}(b) to (d), Movie~S5]. These trajectories share a characteristic feature of C\&W motion in hyperactivated sperm, namely the long duration of both phases. Interestingly, circling occurred even in Zone~4, far from the target. This suggests that circling also serves a function during the search, in addition to keeping the swimmer near the target at the end of an episode.

One possibility is that circling allows the agent to sample its zone repeatedly and redirect wandering when successive observations give the same zone label for an extended period. Circling within a uniform zone cannot by itself reveal the direction of the target.
Dividing the length of each color-coded path segment by $U$, we estimate that swimmers spent an average of $60\,\mathrm{s}$ circling and $40\,\mathrm{s}$ wandering per $100\,\mathrm{s}$ episode across all trajectories shown in Fig.~\ref{fig:4}(b) to (d) after training. These estimates sum over all bouts of each mode within an episode. The total time spent in each phase per episode corresponds to roughly $10^3$ flagellar beat cycles (approximately 1200 beats circling and 800 beats wandering). These results indicate that C\&W emerges under information-scarce conditions and suggest a potential role for C\&W in the search process.

At the three higher angular speeds, approximately $60\%$ to $75\%$ of episodes ended in the target region [Fig.~\ref{fig:4}(e)]. At $0.5\,\mathrm{rad/s}$, success remained below $10\%$ for most of training [Fig.~\ref{fig:4}(e)]. These results suggest that the increase in angular speed associated with chemical stimulation may favor the emergence of C\&W as a search strategy. The difference in success rate between this lowest speed and the three higher speeds exceeded the variation among the three higher speeds. These data do not establish a preferred speed among $1$, $2$, and $3\,\mathrm{rad/s}$.
\begin{figure}[!b]
\centering
\includegraphics[width=\linewidth]{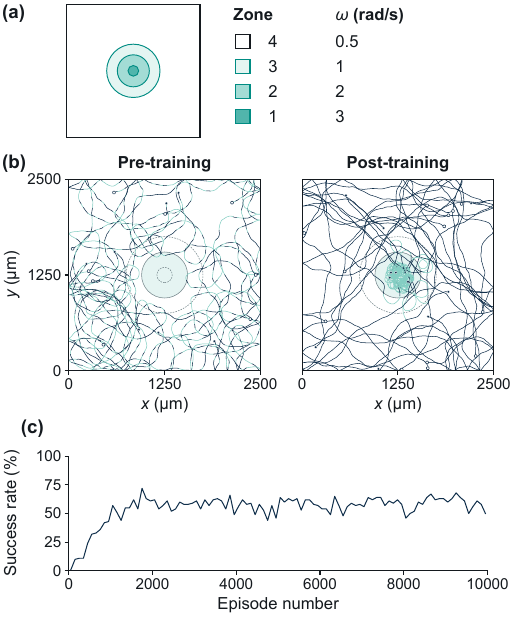}
\caption{Search with spatially varying angular speed. (a) The angular speed increases from $0.5\,\mathrm{rad/s}$ in Zone~4 to $3\,\mathrm{rad/s}$ in Zone~1. (b) Trajectories before and after training. (c) Success rate calculated as in Fig.~\ref{fig:4}(e).}
\label{fig:5}
\end{figure}
The probability of circling in Zone~4 was $25\%$, $40\%$, and $15\%$ at $\omega=1$, $2$, and $3\,\mathrm{rad/s}$, respectively. This nonmonotonic dependence of circling probability on angular speed warrants further theoretical and computational investigation.

\textbf{Spatially varying angular speed.}
Finally, we simulated a scenario in which the angular speed increased as the agent moved toward the target. We assigned $\omega=0.5$, $1$, $2$, and $3\,\mathrm{rad/s}$ to Zones~4, 3, 2, and 1, respectively [Fig.~\ref{fig:5}(a)].

In this scenario, the success rate again reached approximately $60\%$. Circling was largely confined to Zones~1 and~2 [Fig.~\ref{fig:5}(b) and (c), Movie~S6]. We observed no circling in Zone~4 in the trajectories shown, suggesting that the agent favored wandering for exploration at low angular speed. These results raise the possibility of a landscape-dependent angular speed threshold below which circling may offer little benefit during search.

Note that the similarities between the trajectories in Figs.~\ref{fig:3} and~\ref{fig:5} arise under different constraints. With spatial coordinates, the agent learns to circle near the target at fixed angular speed. In the zone-based model, however, the imposed increase in $\omega$ reduces the circling radius $U/\omega$ near the target. Thus, spatially localized circling alone does not establish how precisely a swimmer senses its position near the target.

\textbf{Conclusion.}
Our results show that intermittent C\&W emerges through reinforcement learning in the zone-based model, where directional information is limited. Given the action space of rolling or suppressing rolling, an agent with exact spatial coordinates learns to wander until it finds the target and then transitions to pure circling upon arrival. However, intermittent C\&W is absent during this approach. Instead, the learned policy represents a primarily deterministic realization of circling and wandering, which is relatively trivial and, given the biological context, unlikely to be physiologically realistic. In the female reproductive tract, given the limited sensory information that sperm can detect and process, the availability and perception of a well-defined chemical gradient cannot be assumed~\cite{ChangSuarez2010}.

On the other hand, the zone-based model may be more physiologically realistic. The agent receives coarse-grained chemical information, and its motility is modulated through changes in rotational dynamics. The two models also use different reward functions, so this comparison alone cannot isolate the effect of spatial information on switching. Remarkably, under these conditions, the learned policy exhibits extended periods of circling and wandering, leading to the emergence of intermittent C\&W. That is, the agent learns to alternate extended bouts of circling and wandering even far from the target and still locates the target reliably. Circling thus appears to serve two purposes in the learned policy: it keeps the swimmer near the target and potentially reorients it after exploring its current zone, where local cues provide no directional information.

Circling near the target alone does not establish how precisely the swimmer senses its position. Increasing the angular speed toward the target in the zone-based landscape produces trajectories similar to those obtained with exact spatial coordinates. This indicates that trajectory shape alone cannot distinguish fine positional sensing in a gradient-based landscape from spatially modulated motility.

In future, a straightforward experimental test would be to track head rolling in sperm swimming through smooth chemoattractant gradients or broad concentration plateaus to determine whether cells switch to intermittent C\&W when local concentration differences become difficult to resolve. These experiments would deepen our understanding of stochastic chemotaxis in mammalian sperm~\cite{ArmonEisenbach2011} and pave the way for developing a physical model of sperm navigation in the female reproductive tract and search for the oocyte.

\bibliography{references}

@article{BergBrown1972,
  author  = {Berg, Howard C. and Brown, Douglas A.},
  title   = {Chemotaxis in {\textit{Escherichia coli}} analysed by three-dimensional tracking},
  journal = {Nature},
  volume  = {239},
  pages   = {500},
  year    = {1972},
  doi     = {10.1038/239500a0}
}

@article{Kurzthaler2024,
  author  = {Kurzthaler, Christina and Zhao, Yongfeng and Zhou, Nan and Schwarz-Linek, Jana and Devailly, Clemence and Arlt, Jochen and Huang, Jian-Dong and Poon, Wilson C. K. and Franosch, Thomas and Tailleur, Julien and Martinez, Vincent A.},
  title   = {Characterization and control of the run-and-tumble dynamics of {\textit{Escherichia coli}}},
  journal = {Phys. Rev. Lett.},
  volume  = {132},
  pages   = {038302},
  year    = {2024},
  doi     = {10.1103/PhysRevLett.132.038302}
}

@article{Segall1986,
  author  = {Segall, J. E. and Block, S. M. and Berg, H. C.},
  title   = {Temporal comparisons in bacterial chemotaxis},
  journal = {Proc. Natl. Acad. Sci. U.S.A.},
  volume  = {83},
  pages   = {8987},
  year    = {1986},
  doi     = {10.1073/pnas.83.23.8987}
}

@article{Nakamura2021,
  author  = {Nakamura, Kento and Kobayashi, Tetsuya J.},
  title   = {Connection between the bacterial chemotactic network and optimal filtering},
  journal = {Phys. Rev. Lett.},
  volume  = {126},
  pages   = {128102},
  year    = {2021},
  doi     = {10.1103/PhysRevLett.126.128102}
}

@article{Mattingly2021,
  author  = {Mattingly, H. H. and Kamino, K. and Machta, B. B. and Emonet, T.},
  title   = {{\textit{Escherichia coli}} chemotaxis is information limited},
  journal = {Nat. Phys.},
  volume  = {17},
  pages   = {1426},
  year    = {2021},
  doi     = {10.1038/s41567-021-01380-3}
}

@article{Tejedor2012,
  author  = {Tejedor, Vincent and Voituriez, Raphael and B{\'e}nichou, Olivier},
  title   = {Optimizing persistent random searches},
  journal = {Phys. Rev. Lett.},
  volume  = {108},
  pages   = {088103},
  year    = {2012},
  doi     = {10.1103/PhysRevLett.108.088103}
}

@article{Rupprecht2016,
  author  = {Rupprecht, Jean-Fran{\c{c}}ois and B{\'e}nichou, Olivier and Voituriez, Raphael},
  title   = {Optimal search strategies of run-and-tumble walks},
  journal = {Phys. Rev. E},
  volume  = {94},
  pages   = {012117},
  year    = {2016},
  doi     = {10.1103/PhysRevE.94.012117}
}

@article{Benichou2005,
  author  = {B{\'e}nichou, O. and Coppey, M. and Moreau, M. and Suet, P.-H. and Voituriez, R.},
  title   = {Optimal search strategies for hidden targets},
  journal = {Phys. Rev. Lett.},
  volume  = {94},
  pages   = {198101},
  year    = {2005},
  doi     = {10.1103/PhysRevLett.94.198101}
}

@article{Benichou2006,
  author  = {B{\'e}nichou, O. and Loverdo, C. and Moreau, M. and Voituriez, R.},
  title   = {Two-dimensional intermittent search processes: An alternative to {L{\'e}vy} flight strategies},
  journal = {Phys. Rev. E},
  volume  = {74},
  pages   = {020102(R)},
  year    = {2006},
  doi     = {10.1103/PhysRevE.74.020102}
}

@article{Benichou2011,
  author  = {B{\'e}nichou, O. and Loverdo, C. and Moreau, M. and Voituriez, R.},
  title   = {Intermittent search strategies},
  journal = {Rev. Mod. Phys.},
  volume  = {83},
  pages   = {81},
  year    = {2011},
  doi     = {10.1103/RevModPhys.83.81}
}

@article{Viswanathan1999,
  author  = {Viswanathan, G. M. and Buldyrev, Sergey V. and Havlin, Shlomo and da Luz, M. G. E. and Raposo, E. P. and Stanley, H. Eugene},
  title   = {Optimizing the success of random searches},
  journal = {Nature},
  volume  = {401},
  pages   = {911},
  year    = {1999},
  doi     = {10.1038/44831}
}

@article{Raposo2003,
  author  = {Raposo, E. P. and Buldyrev, Sergey V. and da Luz, M. G. E. and Santos, M. C. and Stanley, H. Eugene and Viswanathan, G. M.},
  title   = {Dynamical robustness of {L{\'e}vy} search strategies},
  journal = {Phys. Rev. Lett.},
  volume  = {91},
  pages   = {240601},
  year    = {2003},
  doi     = {10.1103/PhysRevLett.91.240601}
}

@article{Lomholt2008,
  author  = {Lomholt, Michael A. and Koren, Tal and Metzler, Ralf and Klafter, Joseph},
  title   = {{L{\'e}vy} strategies in intermittent search processes are advantageous},
  journal = {Proc. Natl. Acad. Sci. U.S.A.},
  volume  = {105},
  pages   = {11055},
  year    = {2008},
  doi     = {10.1073/pnas.0803117105}
}

@article{Levernier2020,
  author  = {Levernier, Nicolas and Textor, Johannes and B{\'e}nichou, Olivier and Voituriez, Rapha{\"e}l},
  title   = {Inverse square {L{\'e}vy} walks are not optimal search strategies for {$d\geq 2$}},
  journal = {Phys. Rev. Lett.},
  volume  = {124},
  pages   = {080601},
  year    = {2020},
  doi     = {10.1103/PhysRevLett.124.080601}
}

@article{Ramakrishnan2023,
  author  = {Ramakrishnan, Rahul O. and Friedrich, Benjamin M.},
  title   = {Learning run-and-tumble chemotaxis with support vector machines},
  journal = {EPL},
  volume  = {142},
  pages   = {47001},
  year    = {2023},
  doi     = {10.1209/0295-5075/acd0d3}
}

@article{Littman2015,
  author  = {Littman, Michael L.},
  title   = {Reinforcement learning improves behaviour from evaluative feedback},
  journal = {Nature},
  volume  = {521},
  pages   = {445},
  year    = {2015},
  doi     = {10.1038/nature14540}
}

@article{Colabrese2017,
  author  = {Colabrese, Simona and Gustavsson, Kristian and Celani, Antonio and Biferale, Luca},
  title   = {Flow navigation by smart microswimmers via reinforcement learning},
  journal = {Phys. Rev. Lett.},
  volume  = {118},
  pages   = {158004},
  year    = {2017},
  doi     = {10.1103/PhysRevLett.118.158004}
}

@article{Singh2023,
  author  = {Singh, Satpreet H. and van Breugel, Floris and Rao, Rajesh P. N. and Brunton, Bingni W.},
  title   = {Emergent behaviour and neural dynamics in artificial agents tracking odour plumes},
  journal = {Nat. Mach. Intell.},
  volume  = {5},
  pages   = {58},
  year    = {2023},
  doi     = {10.1038/s42256-022-00599-w}
}

@article{Caraglio2024,
  author  = {Caraglio, Michele and Kaur, Harpreet and Fiderer, Lukas J. and L{\'o}pez-Incera, Andrea and Briegel, Hans J. and Franosch, Thomas and Mu{\~n}oz-Gil, Gorka},
  title   = {Learning how to find targets in the micro-world: The case of intermittent active {Brownian} particles},
  journal = {Soft Matter},
  volume  = {20},
  pages   = {2008},
  year    = {2024},
  doi     = {10.1039/D3SM01680C}
}

@article{MunozGil2024,
  author  = {Mu{\~n}oz-Gil, Gorka and L{\'o}pez-Incera, Andrea and Fiderer, Lukas J. and Briegel, Hans J.},
  title   = {Optimal foraging strategies can be learned},
  journal = {New J. Phys.},
  volume  = {26},
  pages   = {013010},
  year    = {2024},
  doi     = {10.1088/1367-2630/ad19a8}
}

@article{Tovazzi2025,
  author  = {Tovazzi, Nicholas and Mu{\~n}oz-Gil, Gorka and Caraglio, Michele},
  title   = {Run-and-tumble particles learning chemotaxis},
  journal = {Soft Matter},
  volume  = {21},
  pages   = {8886},
  year    = {2025},
  doi     = {10.1039/D5SM01040C}
}

@article{Rode2024,
  author  = {Rode, Julian and Novak, Maja and Friedrich, Benjamin M.},
  title   = {Information theory of chemotactic agents using both spatial and temporal gradient sensing},
  journal = {PRX Life},
  volume  = {2},
  pages   = {023012},
  year    = {2024},
  doi     = {10.1103/PRXLife.2.023012}
}

@article{Alonso2024,
  author  = {Alonso, Albert and Kirkegaard, Julius B.},
  title   = {Learning optimal integration of spatial and temporal information in noisy chemotaxis},
  journal = {PNAS Nexus},
  volume  = {3},
  pages   = {pgae235},
  year    = {2024},
  doi     = {10.1093/pnasnexus/pgae235}
}

@article{LoisyEloy2022,
  author  = {Loisy, Aurore and Eloy, Christophe},
  title   = {Searching for a source without gradients: How good is infotaxis and how to beat it},
  journal = {Proc. R. Soc. A},
  volume  = {478},
  pages   = {20220118},
  year    = {2022},
  doi     = {10.1098/rspa.2022.0118}
}

@article{Zaferani2026,
  author = {Zaferani, Meisam and Baouche, Yanis and
            Lago-Alvarez, Yamilka and Pandya, Anish and
            Cheong, Soon Hon and Petry, Sabine and
            Kurzthaler, Christina and Stone, Howard A.},
  title = {Sperm hyperactivation drives a
           circling-and-wandering swimming behavior},
  journal = {Nat. Commun.},
  volume = {17},
  pages = {4475},
  year = {2026},
  doi = {10.1038/s41467-026-70143-6}
}

@article{PerezCerezales2015,
  author = {Perez-Cerezales, Serafin and
            Boryshpolets, Sergii and Eisenbach, Michael},
  title = {Behavioral mechanisms of mammalian
           sperm guidance},
  journal = {Asian J. Androl.},
  volume = {17},
  pages = {628},
  year = {2015},
  doi = {10.4103/1008-682X.154308}
}

@article{Zaferani2023,
  author = {Zaferani, Meisam and Abbaspourrad, Alireza},
  title = {Biphasic Chemokinesis of Mammalian Sperm},
  journal = {Phys. Rev. Lett.},
  volume = {130},
  pages = {248401},
  year = {2023},
  doi = {10.1103/PhysRevLett.130.248401}
}

@article{Masoudi2025,
  author = {Masoudi, Mohammad Hossein and Naji, Ali},
  title = {Smart navigation through a rotating barrier:
           Deep reinforcement learning with application
           to size-based separation of active microagents},
  journal = {J. Chem. Phys.},
  volume = {162},
  pages = {144904},
  year = {2025},
  doi = {10.1063/5.0269792}
}

@article{Liu2025,
  author = {Liu, Yangzhe and Pak, On Shun and
            Tsang, Alan C. H.},
  title = {Learning to Navigate in Chemical Fields
           Without a Map at Low Reynolds Numbers},
  journal = {Adv. Sci.},
  volume = {12},
  pages = {e10092},
  year = {2025},
  doi = {10.1002/advs.202510092}
}

@article{Kromer2020,
  author  = {Kromer, Justus A. and de la Cruz, Noelia and Friedrich, Benjamin M.},
  title   = {Chemokinetic Scattering, Trapping, and Avoidance of Active Brownian Particles},
  journal = {Phys. Rev. Lett.},
  volume  = {124},
  pages   = {118101},
  year    = {2020},
  doi     = {10.1103/PhysRevLett.124.118101}
}

@article{Kaupp2008,
  author  = {Kaupp, U. Benjamin and Kashikar, Nachiket D. and Weyand, Ingo},
  title   = {Mechanisms of Sperm Chemotaxis},
  journal = {Annu. Rev. Physiol.},
  volume  = {70},
  pages   = {93--117},
  year    = {2008},
  doi     = {10.1146/annurev.physiol.70.113006.100654}
}

@article{Friedrich2007,
  author  = {Friedrich, Benjamin M. and J{\"u}licher, Frank},
  title   = {Chemotaxis of sperm cells},
  journal = {Proc. Natl. Acad. Sci. U.S.A.},
  volume  = {104},
  pages   = {13256--13261},
  year    = {2007},
  doi     = {10.1073/pnas.0703530104}
}

@article{Alvarez2014,
  author  = {Alvarez, Luis and Friedrich, Benjamin M. and Gompper, Gerhard and Kaupp, U. Benjamin},
  title   = {The computational sperm cell},
  journal = {Trends Cell Biol.},
  volume  = {24},
  pages   = {198--207},
  year    = {2014}
}

@article{Hamzeh2026,
  author  = {Hamzeh, Hussein and Gong, A. and Balbach, M. and Fridman, D. and K{\"o}rschen, H. G. and Pascal, R. and Lavryk, F. and Rennhack, A. and Seifert, R. and Hernandez-Clavijo, A. and Pifferi, S. and Dusend, V. and Fleischmann, B. K. and Sasse, P. and Menini, A. and Friedrich, Benjamin M. and Alvarez, Luis and Kaupp, U. Benjamin},
  title   = {Deciphering Rapid Cell Signaling and Control of Cell Motility by Reverse Opto-Chemical Engineering},
  journal = {PRX Life},
  volume  = {4},
  pages   = {013020},
  year    = {2026},
  doi     = {10.1103/hlkj-7yxd}
}

@article{Friedrich2008,
  author  = {Friedrich, Benjamin M. and J{\"u}licher, Frank},
  title   = {The stochastic dance of circling sperm cells: sperm chemotaxis in the plane},
  journal = {New J. Phys.},
  volume  = {10},
  pages   = {123025},
  year    = {2008}
}

@article{Friedrich2009,
  author  = {Friedrich, Benjamin M. and J{\"u}licher, Frank},
  title   = {Steering Chiral Swimmers along Noisy Helical Paths},
  journal = {Phys. Rev. Lett.},
  volume  = {103},
  pages   = {068102},
  year    = {2009},
  doi     = {10.1103/PhysRevLett.103.068102}
}

@article{Lange2021,
  author  = {Lange, Steffen and Friedrich, Benjamin M.},
  title   = {Sperm chemotaxis in marine species is optimal at physiological flow rates according to theory of filament surfing},
  journal = {PLoS Comput. Biol.},
  volume  = {17},
  pages   = {e1008826},
  year    = {2021},
  doi     = {10.1371/journal.pcbi.1008826}
}

@article{Kromer2018,
  author  = {Kromer, Justus A. and M{\"a}rcker, Steffen and Lange, Steffen and Baier, Christel and Friedrich, Benjamin M.},
  title   = {Decision making improves sperm chemotaxis in the presence of noise},
  journal = {PLoS Comput. Biol.},
  volume  = {14},
  pages   = {e1006109},
  year    = {2018},
  doi     = {10.1371/journal.pcbi.1006109}
}

@article{Auconi2022,
  author  = {Auconi, Andrea and Novak, Maja and Friedrich, Benjamin M.},
  title   = {Gradient sensing in Bayesian chemotaxis},
  journal = {Europhys. Lett.},
  volume  = {138},
  pages   = {ac6620},
  year    = {2022},
  doi     = {10.1209/0295-5075/ac6620}
}

@article{Eisenbach2006,
  author  = {Eisenbach, Michael and Giojalas, Laura C.},
  title   = {Sperm guidance in mammals: an unpaved road to the egg},
  journal = {Nat. Rev. Mol. Cell Biol.},
  volume  = {7},
  number  = {4},
  pages   = {276--285},
  year    = {2006},
  doi     = {10.1038/nrm1893}
}

@article{ChangSuarez2010,
  author  = {Chang, Haixin and Suarez, Susan S.},
  title   = {Rethinking the Relationship Between Hyperactivation and Chemotaxis in Mammalian Sperm},
  journal = {Biology of Reproduction},
  year    = {2010},
  volume  = {83},
  number  = {4},
  pages   = {507-513},
  doi     = {10.1095/biolreprod.109.083113}
}

@article{ArmonEisenbach2011,
  author  = {Armon, Leah and Eisenbach, Michael},
  title   = {Behavioral Mechanism during Human Sperm Chemotaxis: Involvement of Hyperactivation},
  journal = {PLoS ONE},
  year    = {2011},
  volume  = {6},
  number  = {12},
  pages   = {e28359},
  doi     = {10.1371/journal.pone.0028359}
}

\end{document}